\documentclass[conference]{IEEEtran}

\usepackage{amsmath,amssymb}
\usepackage{graphicx}
\usepackage{xcolor}

\usepackage{booktabs}
\usepackage{tabularx,array}
\usepackage{multirow}
\usepackage{tikz}
\usetikzlibrary{arrows.meta,positioning,calc,patterns}
\usepackage{cite}
\usepackage{url}
\usepackage{balance}

\newcommand{\LLMJABHCommonLegend}[2]{%
\begin{tikzpicture}[baseline=(current bounding box.center)]
  \draw[black, fill=white, pattern=north east lines] (0,0) rectangle (0.28,0.16);
  \node[anchor=west, font=\scriptsize] at (0.38,0.08) {#1};
  \draw[black, fill=gray!25] (3.18,0) rectangle (3.46,0.16);
  \node[anchor=west, font=\scriptsize] at (3.56,0.08) {#2};
\end{tikzpicture}%
}

\newcommand{\BHpanel}[1]{%
  \IfFileExists{#1_R3.pdf}{\includegraphics[width=\linewidth]{#1_R3.pdf}}%
                         {\includegraphics[width=\linewidth]{#1.pdf}}}
\begin{document}
\lefthyphenmin=2\relax
\righthyphenmin=3\relax

\title{LLM-Guided Adaptive Joint Cell--Satellite\\Association and Beam Hopping in\\Dense LEO Networks
}

\author{\IEEEauthorblockN{Fitsum Debebe Tilahun
 and
Chung G. Kang}
\IEEEauthorblockA{School of Electrical Engineering, Korea University, Seoul, Republic of Korea\\
Email: \{fitsum\_debebe, ccgkang\}@korea.ac.kr
}} 

\maketitle


\begin{abstract}
In dense low-earth-orbit (LEO) satellite networks, changing service priorities and traffic forecasts can alter which cells should receive service in each beam-hopping (BH) slot. A gateway must translate these changes into coordinated association and scheduling decisions while controlling interference. We introduce LLM-JABH, a framework that uses a large language model (LLM) to propose joint cell--satellite association and BH policies. The LLM combines the current objective with feedback on poorly served cells to revise a compact set of policy parameters without retraining. A deterministic decoder enforces structural constraints, and a wireless simulator evaluates each policy. Under static fairness, LLM-JABH achieves a mean minimum satisfaction of 0.466 versus 0.468 for differential evolution. After a priority change, the mean weighted satisfaction increases by 0.083 over the deployed policy. When evaluated against realized demand, the same framework raises mean minimum satisfaction from 0.178 with current-state planning to 0.386 with an imperfect forecast of hotspot demand.
\end{abstract}


\section{Introduction}
Following 3GPP Release 17, which introduced the first normative requirements for non-terrestrial networks (NTNs) \cite{3gppRel17}, dense low-earth-orbit (LEO) satellite networks can provide broad coverage and high spatial reuse, but their downlink operation requires tightly coupled resource-allocation and scheduling decisions under strongly nonuniform traffic. In each slot, a satellite can illuminate only a limited number of cells, while overlapping footprints allow several satellites to serve the same region. The gateway must therefore determine both the serving satellite of each cell and the slots in which that cell is illuminated. These decisions jointly shape load distribution, cochannel interference, weakest-cell service, and unmet traffic. Coordinating cell--satellite association, beam hopping (BH), and precoding is therefore a central satellite resource-management task for using limited beam resources efficiently while protecting fairness across unevenly loaded cells \cite{lin2023multisat,cui2025joint}.

Existing studies address this challenge using matching, alternating optimization, deep reinforcement learning, NOMA, selective precoding, and hybrid precoding \cite{cui2025joint,lin2022dynamic,wang2022noma,ginesi2018joint,chen2023selective,han2024hybrid}. In particular, \cite{cui2025joint} jointly optimizes multisatellite association, BH, and precoding through matching and alternating optimization. Such methods embed valuable wireless knowledge and can perform strongly for a prescribed objective. However, practical LEO gateway operation may require the same satellite resource-allocation framework to be retargeted when service priorities change, minimum-fairness requirements are introduced, or forecast information indicates an emerging hotspot. Numerical optimizers can accommodate revised objectives by changing the fitness function. A separate question is how candidate generation can exploit service requirements, predicted traffic, and feedback from previously evaluated policies.

A large language model (LLM) is attractive for candidate generation because it can interpret structured descriptions of network state, constraints, priorities, forecasts, and previous candidate evaluations, then propose coordinated changes to a compact policy representation. LLMs have recently been studied as iterative optimizers and program-search engines \cite{yang2024optimizer,romera2024funsearch}, alongside emerging wireless-oriented surveys and frameworks \cite{zhou2024telecom,shao2024wirelessllm}. Building on this direction, we introduce LLM-JABH, an LLM-guided gateway satellite resource-allocation framework for context-aware joint cell--satellite association and BH at the slower NTN reconfiguration timescale. A prompt builder summarizes the network state, current objective, best policies, diverse alternatives, and bottleneck diagnostics. The LLM returns bounded JSON candidates, and a deterministic decoder converts them into feasible association and BH decisions. A common wireless simulator then computes DMMSE precoding, SINR, delivered traffic, and the resulting service metrics, which are fed back over a small number of in-context rounds. The directly decoded raw LLM policy is the primary output, while optional local refinement is applied only afterward as a supplementary improvement.

The contributions are threefold. First, we formulate a unified dense-LEO satellite resource-allocation problem for joint association and BH that supports static max--min fairness, service-priority retargeting, and forecast-aware operation under common structural constraints. Second, we develop an LLM-guided in-context optimization framework with a compact policy representation, deterministic feasibility-preserving decoding, separate evaluation of the decoded LLM output, and optional simulator-guided local improvement. Third, we compare LLM-JABH with wireless benchmarks and numerical search under matched evaluation budgets for each operating objective.

\section{System Model and Problem Formulation}
\subsection{Dense LEO Downlink System Model}
\begingroup
We consider a dense LEO downlink with $Q$ satellites and $K$ earth-fixed cells. Each satellite reuses the full bandwidth and forms at most $M$ simultaneous beams per slot. Overlapping footprints may place a cell in view of several satellites, while nonuniform traffic and limited beam resources prevent simultaneous service to all visible cells. The resource-allocation design therefore jointly selects a serving satellite for each cell and schedules its illuminated slots. \textcolor{black}{Let $\beta_{qk},a_{qkt},v_{qk}\in\{0,1\}$ denote association, slotwise illumination, and visibility, respectively. Their unit values indicate that satellite $q$ serves cell $k$, illuminates it in slot $t$, and meets the minimum elevation requirement. Collecting $\beta_{qk}$ and $a_{qkt}$ gives $\boldsymbol\beta\in\{0,1\}^{Q\times K}$ and $\mathbf A\in\{0,1\}^{Q\times K\times N_s}$, while feasibility requires $\beta_{qk}\le v_{qk}$.} The association and BH schedule remain fixed over each period of duration $T_{\mathrm{BH}}=N_sT_{\mathrm{slot}}$, while the corresponding cell-illumination pattern is followed across the $N_s$ slots and the digital precoders are recomputed slot by slot.

Channels are quasi-static within one BH period and follow the dominant LoS model $\mathbf h_{qk}=\sqrt{g_{qk}}\,\mathbf a_{qk}$, where $g_{qk}$ includes antenna gains, free-space loss, and elevation-dependent atmospheric attenuation, and $\mathbf a_{qk}$ is the steering vector. For $\mathcal K_{q,t}=\{k:a_{qkt}=1\}$, normalized steering beams form $\mathbf V_{q,t}$ and the effective channel satisfies $[\mathbf H_{q,t}^{\mathrm{eff}}]_{k,j}=\mathbf h_{qk}^{H}\mathbf v_{qj}$. The DMMSE/RZF digital precoder is
\begin{equation}
\widetilde{\mathbf W}_{q,t}=(\mathbf H_{q,t}^{\mathrm{eff}})^H
\big(\mathbf H_{q,t}^{\mathrm{eff}}(\mathbf H_{q,t}^{\mathrm{eff}})^H+\alpha\mathbf I\big)^{-1},
\label{eq:dmmse}
\end{equation}
and is normalized to the satellite power budget. With $\mathbf b_{qj,t}=\mathbf V_{q,t}\mathbf w_{qj,t}$, define $p_{qj\to k,t}=|\mathbf h_{qk}^{H}\mathbf b_{qj,t}|^2$. Consequently, if cell $k$ is served by $q_k$, its SINR is
\begin{equation}
\gamma_{k,t}=\frac{p_{q_kk\to k,t}}
{\displaystyle\sum_{\substack{j\in\mathcal K_{q_k,t}\\j\ne k}}p_{q_kj\to k,t}
+\displaystyle\sum_{q\ne q_k}\sum_{j\in\mathcal K_{q,t}}p_{qj\to k,t}+\sigma_k^2}.
\label{eq:sinr}
\end{equation}
The two denominator sums represent intra- and inter-satellite interference, respectively. DMMSE suppresses only the former because satellites perform precoding independently. Let $D_k=d_kT_{\mathrm{BH}}$ be the traffic requested by cell $k$ over one BH period. Across its illuminated slots, $S_k$ is the delivered traffic and $\rho_k$ is the demand-satisfaction ratio:
\begin{align}
S_k&=BT_{\mathrm{slot}}\sum_{t=1}^{N_s}a_{q_kkt}\log_2(1+\gamma_{k,t}),
\label{eq:traffic}\\
\rho_k&=\min\!\{S_k/D_k,1\},
\label{eq:satisfaction}
\end{align}
The cap in \eqref{eq:satisfaction} prevents service delivered beyond a cell's request from compensating for unmet demand elsewhere. All schemes evaluated in Section~IV share the same channel, analog steering, power constraint, and DMMSE processing.
\endgroup

\begin{figure*}[!t]
\centering
\includegraphics[width=0.87\textwidth]{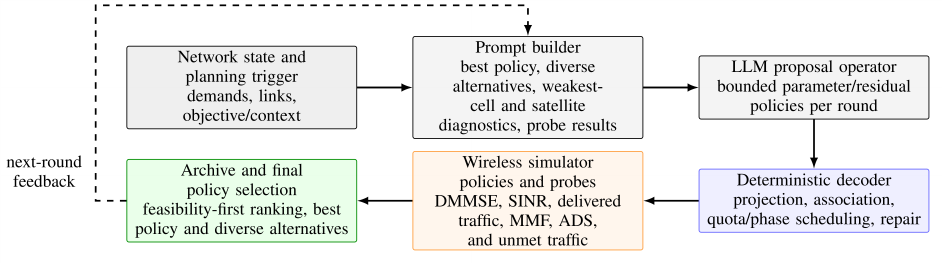}
\caption{\textcolor{black}{Prompt-guided LLM-JABH workflow for context-aware joint cell--satellite association and beam-hopping adaptation.}}
\label{fig:workflow}
\end{figure*}

\subsection{Unified Fairness-, Priority-, and Forecast-Aware Problem Formulation}
\begingroup
Association and BH decisions determine serving-link quality, satellite load, cochannel interference, and $\boldsymbol\rho=[\rho_1,\ldots,\rho_K]^T$. To represent the three operating conditions within one formulation, we associate each mode $o\in\{\mathrm{stat},\pi,\mathrm{fut}\}$ with a demand vector $\mathbf D_o$ and utility $F_o(\cdot)$. These modes correspond to current-demand fairness, priority-aware retargeting, and forecast-aware allocation under predicted demand. The unified joint cell--satellite association and BH-pattern design problem is
\begin{subequations}\label{prob:general}
\begin{align}
\underset{\boldsymbol\beta,\mathbf A}{\operatorname{maximize}}\quad
&F_o\!\left(\boldsymbol\rho(\boldsymbol\beta,\mathbf A;\mathbf D_o)\right),
\label{prob:objective}\\
\operatorname{subject~to}\quad
&\sum_{q=1}^{Q}\beta_{qk}=1, &&\forall k, \label{prob:assoc}\\
&\beta_{qk}\le v_{qk}, &&\forall q,k, \label{prob:visibility}\\
&a_{qkt}\le\beta_{qk}, &&\forall q,k,t, \label{prob:consistency}\\
&\sum_{k=1}^{K}a_{qkt}\le M, &&\forall q,t, \label{prob:beams}\\
&\beta_{qk},a_{qkt}\in\{0,1\}, &&\forall q,k,t, \label{prob:binary}\\
&G_j\!\left(\boldsymbol\rho,D_{\mathrm{unmet}}\right)\ge0,
&&j=1,\ldots,J_o. \label{prob:guards}
\end{align}
\end{subequations}
Constraints~\eqref{prob:assoc}--\eqref{prob:beams} enforce one visible serving satellite per cell, association-consistent illumination, and the per-slot beam limit. The optional guards in \eqref{prob:guards} protect complementary service measures when the objective is retargeted. Since $\boldsymbol\rho$ follows from the channel, precoding, and interference model in Section~II-A and both decision sets are binary, \eqref{prob:general} is a coupled nonconvex combinatorial problem.

Static fairness uses the nominal demand realization, $\mathbf D_{\mathrm{stat}}=\mathbf D$, and maximizes the least-served-cell satisfaction,
\begin{equation}
F_{\mathrm{MMF}}(\boldsymbol\rho)=\min_k\rho_k.
\label{eq:mmf}
\end{equation}
We additionally report
\begin{align}
\mathrm{ADS}&=\frac{1}{K}\sum_{k=1}^{K}\rho_k,
\label{eq:ads}\\
D_{\mathrm{unmet}}&=\frac{1}{T_{\mathrm{BH}}}
\sum_{k=1}^{K}(D_k-S_k)^+,
\label{eq:unmet}
\end{align}
where ADS is the average capped satisfaction, $D_{\mathrm{unmet}}$ is the aggregate unsatisfied traffic rate, and $(x)^+=\max\{x,0\}$. These metrics complement the weakest-cell objective with network-wide service information. Building on the same current traffic snapshot, priority-aware retargeting assigns nonnegative importance weights $\pi_k$,
\begin{equation}
F_{\pi}(\boldsymbol\rho)=U_{\pi}
=\frac{\sum_{k=1}^{K}\pi_k\rho_k}{\sum_{k=1}^{K}\pi_k}.
\label{eq:priority}
\end{equation}
An MMF floor in \eqref{prob:guards} prevents improved priority service from excessively degrading the remaining cells. Forecast-aware planning is instead proactive rather than slot-dynamic: it designs one feasible association and BH pattern from $\mathbf D_{\mathrm{fut}}=\widehat{\mathbf D}^{\mathrm{fut}}$ and evaluates that fixed policy under the realized future traffic $\mathbf D^{\mathrm{true}}$. Thus, all three modes share the same wireless model and structural constraints. Their utilities, service guards, and traffic inputs can differ.
\endgroup

\section{LLM-Guided Context-Aware Satellite Resource-Allocation Framework}
LLM-JABH operates at the gateway reconfiguration timescale. Once a policy is selected, its association and BH schedule are executed over the corresponding BH period, while DMMSE precoding remains deterministic and slotwise.

\subsection{Prompt construction and iterative in-context optimization}
LLM-JABH uses in-context learning to adapt proposals without updating model parameters. After each round, the gateway feeds the LLM selected feasible policies and bottleneck diagnostics from the wireless simulator.

At round $r$, the prompt $\mathcal P_r$ combines the operating mode, traffic state, retained policies, wireless diagnostics, and bounded JSON specification. The update is
\begin{equation}
\mathcal P_{r+1}=\mathcal B\!\left(o,\mathbf D_o,\mathcal E_r,\mathcal D_r\right),
\label{eq:prompt-update}
\end{equation}
where $\mathcal B(\cdot)$ is the prompt builder, $\mathcal E_r$ is the retained feasible-policy set, and $\mathcal D_r$ is the wireless diagnostic feedback. Fig.~\ref{fig:workflow} summarizes the proposal, decoding, evaluation, selection, and feedback loop. Before the first round and during search, the simulator also tests local changes to individual parameters, policy decisions, and combinations of the two. The prompt reports the effects of these probes on service metrics. Probe results guide subsequent proposals, but only decoded LLM proposals compete for the raw output.

\subsection{LLM output and deterministic policy decoding}
The joint association and beam-hopping decision consists of the association matrix
$\boldsymbol\beta\in\{0,1\}^{Q\times K}$ and the slotwise BH pattern
$\mathbf A\in\{0,1\}^{Q\times K\times N_s}$. Direct generation would require the LLM to coordinate $QK(1+N_s)$ binary entries under coupled constraints. For example, $Q=6$, $K=80$, and $N_s=20$ yield 10,080 binary entries. To reduce this burden, LLM-JABH uses a bounded JSON candidate containing a compact 11-dimensional global parameter vector and, when needed, a small set of residual actions. The global fields comprise the load, link, and adjacency weights $(w_L,w_G,w_A)$; the uniform-service blend $\lambda$; the demand, gain, and priority exponents $(\alpha_D,\alpha_G,\alpha_\pi)$; the association-priority exponent $\alpha_{\pi,a}$; and the phase-spreading controls $(s_\phi,c_x,c_y)$. A candidate may specify bounded changes relative to a retained policy or a complete absolute parameter vector. If simulator feedback reveals a few persistent local bottlenecks, the JSON may additionally include sparse residual actions that modify one cell's relative service weight, shift its cyclic phase, or exchange the serving satellites of two cells. The decoder validates all fields, rejects invalid, duplicate, or visibility-violating actions, and maps the accepted values into the full integer association and BH policy.

\subsubsection{Cell--satellite association}
The decoder processes cells in descending effective association demand, $D_k^{\mathrm{assoc}}=D_k\pi_k^{\alpha_{\pi,a}}$, so that high-demand or high-priority cells are considered while more satellite choices remain. For each visible satellite $q$, it computes the cost of assigning cell $k$ to $q$ as
\begin{equation}
s_{qk}=w_L\frac{L_q}{\bar L}+w_A I_{qk}-w_G\widetilde g_{qk},
\label{eq:association-score}
\end{equation}
where $L_q$ is the effective demand already assigned to satellite $q$, $\bar L$ is the mean satellite load, $I_{qk}$ is the normalized adjacency pressure from nearby cells already assigned to $q$ (a local proxy for surrounding interference), and $\widetilde g_{qk}$ is the normalized link gain. Hence, load and adjacency pressure increase the cost, whereas link quality reduces it.

Using these costs, the decoder selects the minimum-$s_{qk}$ visible candidate according to
\begin{equation}
q_k^{\star}=\arg\min_{q:\,v_{qk}=1}s_{qk},
\label{eq:association-choice}
\end{equation}
then sets $\beta_{q_k^{\star}k}=1$ and updates $L_{q_k^{\star}}$ before processing the next cell. Thus, the LLM specifies the network-wide load--interference--link tradeoff, whereas the decoder combines those weights with the measured state to make each discrete assignment. When the JSON provides an optional residual association action, the decoder may subsequently exchange the serving satellites of two selected cells, such as cells $i$ and $j$, provided that both cross-associations remain visible. This bounded exchange corrects a locally unfavorable pair only when such a targeted change is proposed, without reconstructing the full association.

\subsubsection{Beam-hopping construction}
Once the association is fixed, the decoder determines how often each cell should be illuminated and then places those illuminations in specific slots. It first computes the normalized service-need score
\begin{equation}
z_k=\frac{\widetilde D_k^{\alpha_D}\widetilde g_k^{\alpha_G}\pi_k^{\alpha_\pi}}
{\operatorname{median}_j\!\left(\widetilde D_j^{\alpha_D}\widetilde g_j^{\alpha_G}\pi_j^{\alpha_\pi}\right)},
\label{eq:service-score}
\end{equation}
where $\widetilde D_k$ and $\widetilde g_k$ are normalized demand and selected-link gain. The score is converted into the bounded integer service priority
\begin{equation}
\omega_k=\operatorname{clip}_{[\omega_{\min},\omega_{\max}]}
\!\left(\operatorname{round}\!\left[\omega_0\bigl(\lambda+(1-\lambda)z_k\bigr)\right]\right).
\label{eq:service-weight}
\end{equation}
Here, $z_k$ captures demand, selected-link quality, and priority, while $\omega_k$ is the bounded weight used to divide beam resources. The blend $\lambda$ controls the balance between uniform service and cell-specific differentiation. A sparse JSON residual may adjust $\omega_k$ for one weak cell without changing the global exponents. The decoder then forms
\begin{equation}
u_k=\omega_k\widetilde D_k^{\eta},
\label{eq:quota-weight}
\end{equation}
where the fixed exponent $\eta$ adds a mild demand correction. 

For the associated-cell set $\mathcal{K}_q$, the decoder divides
satellite $q$'s $N_sM$ beam-slot opportunities in proportion to $u_k$.
When capacity permits, each cell first receives one illumination, and
the remaining fractional share is
\begin{equation}
n_k^{b}
=
1+(N_sM-|\mathcal{K}_q|)
\frac{u_k}{\sum_{j\in\mathcal{K}_q}u_j},
\qquad k\in\mathcal{K}_q .
\label{eq:quota}
\end{equation}
Hamilton apportionment converts these shares into integer quotas
$n_k\leq N_s$. The decoder then distributes the $n_k$ illuminations across the BH period
using the preferred cyclic phase
\begin{equation}
\phi_k =
\left(
ks_{\phi}+c_xx_k^{\mathrm{bin}}+c_yy_k^{\mathrm{bin}}
\right)\bmod N_s,
\label{eq:phase}
\end{equation}
and target positions
\begin{equation}
\tau_{k,m}
=
\operatorname{round}
\left(
\phi_k+\frac{mN_s}{\max(n_k,1)}
\right)
\bmod N_s .
\label{eq:target}
\end{equation}
The phase $\phi_k$, determined by the cell index and spatial coordinates,
spreads the $n_k$ illuminations across the BH period; an optional residual
may shift it for a persistent weak cell.

For each scheduled illumination, the decoder considers the feasible
slot set $\mathcal{T}_{qk,m}$ and selects
\begin{equation}
t_{k,m}^{\star}
=
\arg\min_{t\in\mathcal{T}_{qk,m}}
\left[
\rho_cN_{k,t}^{\mathrm{conf}}
+\rho_oN_{q,t}^{\mathrm{occ}}
+\rho_{\phi}d_{\mathrm{cyc}}(t,\tau_{k,m})
\right].
\label{eq:slot-choice}
\end{equation}
Here, $N_{k,t}^{\mathrm{conf}}$ counts adjacent active cells,
$N_{q,t}^{\mathrm{occ}}$ is the satellite beam occupancy, and
$d_{\mathrm{cyc}}$ is the cyclic distance from the target.
Final repair removes inconsistencies, enforces the $M$-beam limit,
fills unused capacity by traffic deficit, and provides at least one
illumination per cell when feasible. The resulting association and
slot schedule define $(\boldsymbol{\beta},\mathbf{A})$.

\subsection{Candidate evaluation, selection, and local improvement}
Each decoded candidate is evaluated using the common wireless model in Section~II. Selection depends on feasibility, the active utility $F_o(\cdot)$, the service guards, and the resulting physical-layer metrics; the performance predicted by the LLM does not determine acceptance. We report the primary LLM-JABH policy and an optional locally improved variant:

\indent\emph{1) LLM-JABH (raw):} The primary policy selected after iterative LLM proposal,
deterministic decoding, feasibility repair, and wireless evaluation,
without subsequent conventional local search.

\indent\emph{2) LLM-JABH (refined):} An optional bounded neighborhood search adjusts selected associations,
service weights, and phases without further LLM calls, retaining only
feasible improvements. Reporting both variants isolates the directly
decoded LLM contribution from the incremental refinement gain.

\begin{table}[!t]
\centering
\caption{Main Simulation Parameters}
\label{tab:parameters}

\footnotesize
\setlength{\tabcolsep}{2pt}

\begin{tabular*}{\columnwidth}
{@{\extracolsep{\fill}}l r l r@{}}
\toprule
Parameter & Value & Parameter & Value\\
\midrule
Satellites $Q$ & 6
    & Ground cells $K$ & 80\\
Altitude & 1200 km
    & Min. elevation & $40^{\circ}$\\
Carrier & 20 GHz
    & Bandwidth & 400 MHz\\
Array size & $24\!\times\!24$
    & Dish diameter & 0.6 m\\
BH slots $N_s$ & 20
    & Slot $T_{\mathrm{slot}}$ & 2 ms\\
Default beams $M$ & 4
    & Beam sweep & $\{3,4,5\}$\\
Mean demand & 400 Mbit/s
    & Demand & Lognormal, $\sigma=0.45$\\
Hotspot count & $\lfloor K/12\rfloor$
    & Hotspot factor & $[2.5,4]$\\
Inner precoder & DMMSE
    & Paired seeds & 8\\
Batch size & 3
    & Max. rounds & 6\\
Weight scale $\omega_0$ & 20
    & Weight bounds & $[1,100]$\\
Demand exp. $\eta$ & 0.25
    & Conflict cost $\rho_c$ & 4\\
Occupancy $\rho_o$ & 0.25
    & Phase cost $\rho_\phi$ & 0.15\\
LLM model & DeepSeek-V3
    & Temperature & 0.35\\
\bottomrule
\end{tabular*}
\end{table}

\section{Simulation Results}
We consider a dense downlink with $Q=6$ LEO satellites and $K=80$ earth-fixed cells, following the OneWeb-based geometry adopted in \cite{cui2025joint}. Each satellite operates at 20~GHz over 400~MHz bandwidth, uses a $24\times24$ array, and illuminates at most $M=4$ cells per slot by default. A BH period contains $N_s=20$ slots of duration $T_{\mathrm{slot}}=2$~ms. The traffic follows a lognormal profile with mean demand 400~Mbit/s and additional hotspot scaling, while all schemes use the same full-frequency-reuse channel model and DMMSE inner precoder.

We use DeepSeek-V3 with the settings in Table~\ref{tab:parameters} and eight paired seeds. After at least four valid rounds, search can stop once a proposal beats the initial context and two consecutive valid rounds yield no improvement.

All benchmarks use the same channels, power limits, and physical-layer processing. \textbf{Random cell association} pairs each cell with a visible satellite and uses either random BH \textbf{(RCA-RBH)} or periodic BH \textbf{(RCA-PBH)}. \textbf{Many-to-one cell association} balances traffic across satellites before periodic BH \textbf{(MCA-PBH)} or swap-matching BH \textbf{(MCA-SMBH)}. The latter swaps slot assignments to reduce interference. \textbf{Random search} \textbf{(RS)} samples as many compact policies as the LLM proposes. \textbf{Differential evolution} \textbf{(DE)} optimizes the same 11 global parameters through the same decoder. We use random mutation with one difference vector and binomial crossover, setting both coefficients to 0.75 with a population of six to eight. Sparse residual actions are available only to LLM-JABH in this comparison. DE receives the combined budget of LLM candidate and diagnostic probe evaluations for each realization. These counts average 57.75, 77.75, and 61.25 for static, priority, and forecast planning, respectively, excluding optional refinement.

We use MCA-SMBH as the reference for the service constraints. For static fairness, we require ADS of at least 97\% of the MCA-SMBH value and unmet traffic no greater than its value under MCA-SMBH. For priority retargeting, 12 uniformly sampled cells receive weight four and the others weight one. Each optimizer ranks feasible policies first, enforcing a minimum satisfaction of 70\% of the deployed MCA-SMBH minimum for that realization. For forecast planning, we isolate demand error by fixing the same 12 hotspot cells in the forecast and realization. Demand rises to $2.7$ times its nominal value in the forecast and $3$ times in the realization.

\begin{figure}[!t]
\centering

\begin{minipage}{0.495\linewidth}
\centering
\BHpanel{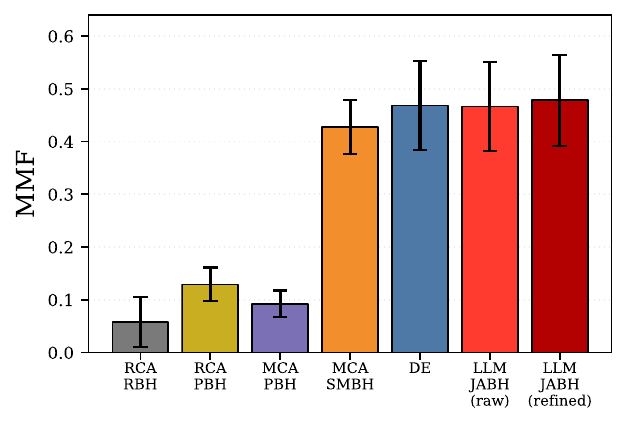}\\
{\footnotesize (a) MMF at $M=4$.}
\end{minipage}\hfill
\begin{minipage}{0.495\linewidth}
\centering
\BHpanel{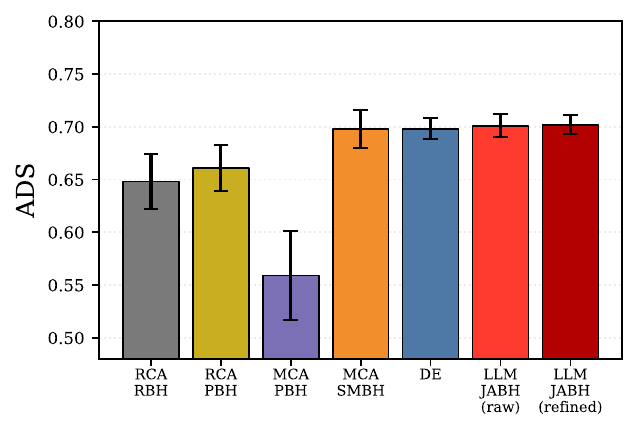}\\
{\footnotesize (b) ADS at $M=4$.}
\end{minipage}

\begin{minipage}{0.495\linewidth}
\centering
\BHpanel{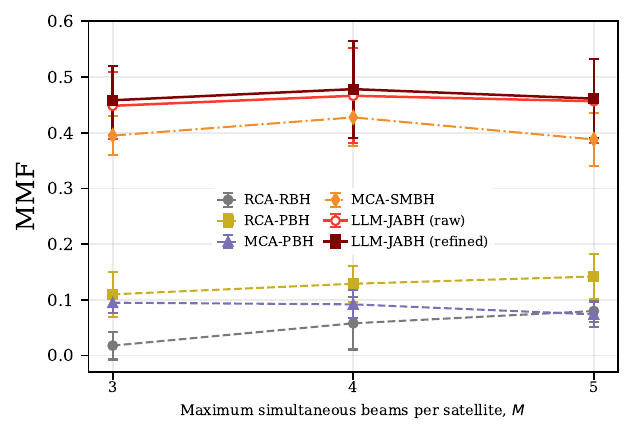}\\
{\footnotesize (c) MMF versus $M$.}
\end{minipage}\hfill
\begin{minipage}{0.495\linewidth}
\centering
\BHpanel{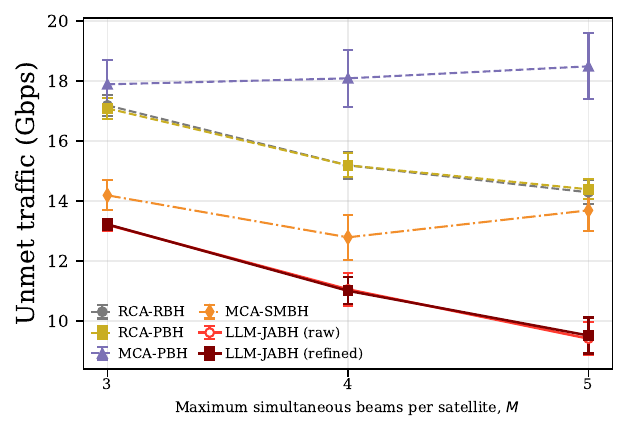}\\
{\footnotesize (d) Unmet traffic versus $M$.}
\end{minipage}

\caption{Static benchmark performance and utilization of the
simultaneous-beam budget.}
\label{fig:static}
\end{figure}

\par\indent\textbf{Static fairness performance and beam-budget utilization:} Fig.~\ref{fig:static}(a) and (b) compares minimum and average satisfaction. MCA-SMBH improves MMF over periodic scheduling by limiting interference. LLM-JABH (raw) achieves mean MMF of 0.466, compared with 0.468 for DE and 0.428 for MCA-SMBH. The paired 95\% $t$-interval for the difference from DE is $[-0.017,0.013]$. Similar ADS values suggest that the gain over MCA-SMBH primarily benefits the weakest cells. RS achieves 0.447. The first valid LLM round yields 0.454, and removing residual actions from the selected raw proposal yields 0.459. More rounds provide both feedback and additional evaluations, so this comparison cannot isolate the effect of feedback.

The beam-budget sweep in Fig.~\ref{fig:static}(c) and (d) further exposes a capacity--interference tradeoff. Increasing $M$ reduces unmet traffic by allowing more cells to be illuminated, but fairness need not improve monotonically because additional cochannel beams can strengthen interference. LLM-JABH (raw) remains comparatively stable across the tested budgets while continuing to reduce unmet traffic as capacity grows. The small MMF benefit and limited aggregate effect of the optional local improvement support its role as a final fairness-oriented adjustment rather than a major restructuring of the raw policy.

\begin{figure}[!t]
\centering
\begin{minipage}{0.495\linewidth}\centering
\BHpanel{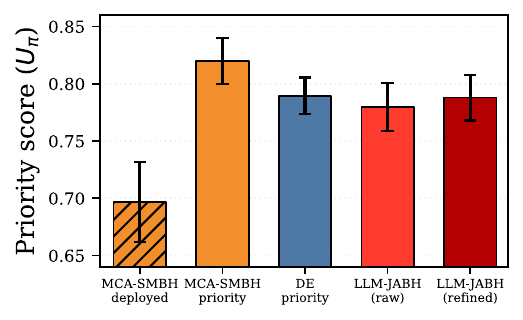}\\
{\footnotesize (a) Priority score.}
\end{minipage}\hfill
\begin{minipage}{0.495\linewidth}\centering
\BHpanel{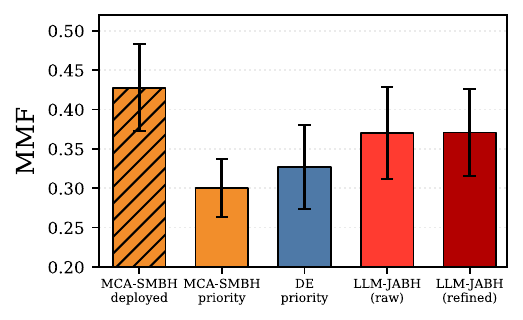}\\
{\footnotesize (b) Resulting MMF.}
\end{minipage}\\[1.5mm]
\begin{minipage}{0.495\linewidth}\centering
\BHpanel{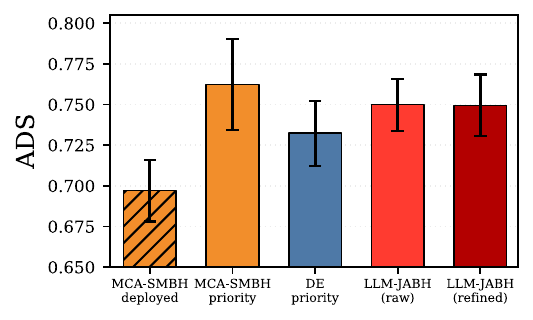}\\
{\footnotesize (c) ADS.}
\end{minipage}\hfill
\begin{minipage}{0.495\linewidth}\centering
\BHpanel{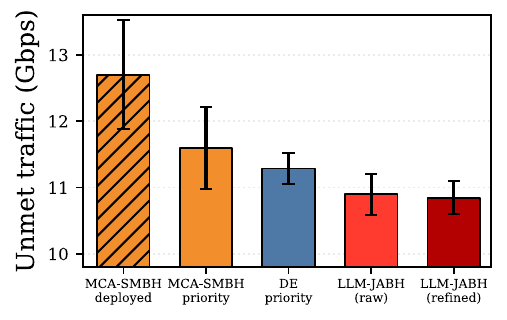}\\
{\footnotesize (d) Unmet traffic.}
\end{minipage}
\par\smallskip\centering\LLMJABHCommonLegend{deployed MMF policy}{reoptimized priority-aware policies}\par
\caption{Service-priority retargeting.}
\label{fig:priority}
\end{figure}

\begin{figure}[!t]
\centering
\begin{minipage}{0.495\linewidth}\centering
\includegraphics[width=\linewidth]{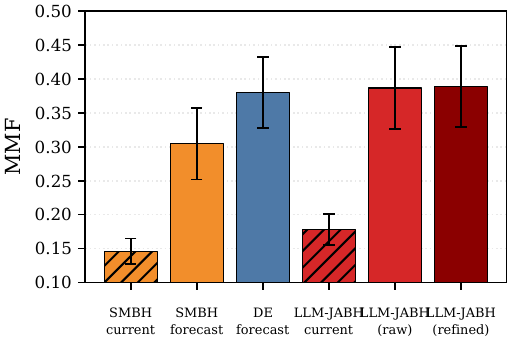}\\
{\footnotesize (a) Hidden-future MMF.}
\end{minipage}\hfill
\begin{minipage}{0.495\linewidth}\centering
\includegraphics[width=\linewidth]{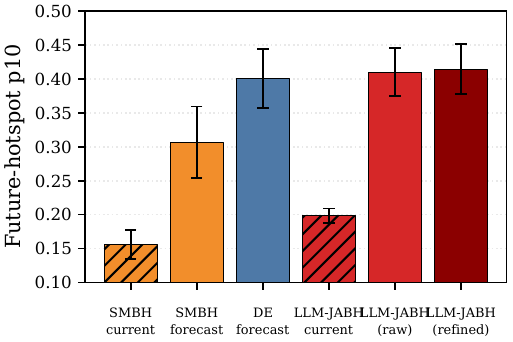}\\
{\footnotesize (b) Hotspot p10.}
\end{minipage}\\[1.5mm]
\begin{minipage}{0.495\linewidth}\centering
\includegraphics[width=\linewidth]{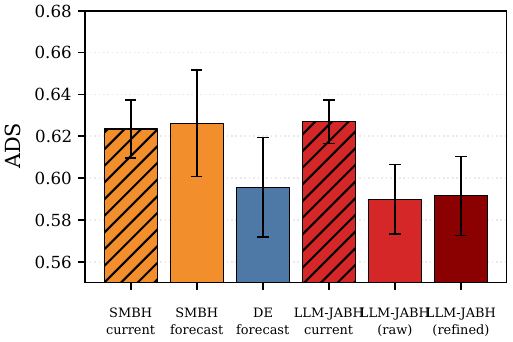}\\
{\footnotesize (c) Hidden-future ADS.}
\end{minipage}\hfill
\begin{minipage}{0.495\linewidth}\centering
\includegraphics[width=\linewidth]{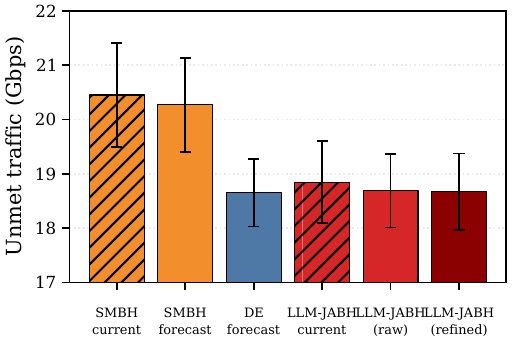}\\
{\footnotesize (d) Unmet traffic.}
\end{minipage}
\par\smallskip\centering\LLMJABHCommonLegend{current-state planning}{forecast-aware planning}\par
\caption{Forecast-aware planning under imperfect future information.}
\label{fig:future}
\end{figure}

\par\indent\textbf{Service-priority retargeting while preserving network-wide fairness:} Fig.~\ref{fig:priority}(a)--(d) shows the effect of changing service priorities. Relative to the deployed MMF policy, LLM-JABH (raw) raises mean priority utility by 0.083 (paired 95\% $t$-interval $[0.067,0.098]$). Priority-specific MCA-SMBH attains the largest priority score and ADS, but its MMF falls to 0.30, near the floor. LLM-JABH (raw) maintains MMF near 0.37 while reducing unmet traffic. Relative to DE, it trades 0.010 in mean priority utility for 0.043 higher mean MMF.
\par\indent\textbf{Forecast-aware planning under imperfect future information:} Fig.~\ref{fig:future}(a) and (b) shows how planning for a predicted hotspot affects service under realized demand. With the forecast, LLM-JABH (raw) raises MMF from 0.178 to 0.386 and the 10th percentile of hotspot satisfaction from 0.199 to 0.410. With identical forecasts, its mean MMF exceeds that of MCA-SMBH by 0.082 (paired 95\% $t$-interval $[0.057,0.107]$) and is close to DE's 0.380. Fig.~\ref{fig:future}(c) and (d) illustrate the trade-off. Relative to current-state planning, ADS falls from 0.627 to 0.590, while unmet traffic decreases slightly from 18.85 to 18.69~Gbit/s. Thus, the revised schedule improves service in the hotspot with little change in aggregate unmet demand.

\par\indent Cumulative API latency averages 189.1, 213.6, and 187.3~s for static, priority, and forecast planning, respectively. The gateway must therefore plan ahead of the 40-ms BH period, during which the decoder's schedule runs without LLM calls.

\balance
\section{Conclusion and Future Work}
LLM-JABH adapts joint cell--satellite association and BH to changing service objectives and forecasts through a common decoder and wireless evaluator. Feedback on poorly served cells guides the next proposal, allowing the gateway to revise its policy without retraining. The raw policy achieves mean static fairness close to DE and retains a larger fairness margin after priority changes at a small cost in weighted utility. Forecast-aware planning improves hotspot service despite underestimated demand growth, although average satisfaction declines. These results support advance planning when the network state remains useful over the inference interval. Future work will investigate alternating optimization of LLM-guided association and BH with quadratic-transform-based multibeam precoding, robustness to imperfect CSI, and receding-horizon traffic prediction in larger moving constellations. We will also compare policies under equal planning deadlines to quantify how inference delays, visibility changes, and handovers affect the service delivered at execution time.

\end{document}